\documentclass[aps,prb,reprint,superscriptaddress,floatfix,longbibliography]{revtex4-2}

\usepackage{graphicx}
\graphicspath{{figs/}}
\usepackage{amsmath,amssymb}
\usepackage{bm}
\usepackage{xcolor}
\usepackage[
    colorlinks=true,
    linkcolor=blue,
    citecolor=blue,
    urlcolor=blue
]{hyperref}
\begin{document}

\title{Thermally emergent tension in a quartic elastic line and the aging limit on creep measurements: a driven magnetic skyrmion chain}

\author{Rodrigo C. Silva}
\email{rodrigo.c.silva@ufes.br}
\affiliation{Departamento de Ci\^{e}ncias Naturais, Universidade Federal do Esp\'{i}rito Santo, Rodovia Governador M\'{a}rio Covas, Bairro Litor\^{a}neo, S\~{a}o Mateus, ES, 29932-540, Brazil}
\author{Ricardo L. Silva}
\affiliation{Departamento de Ci\^{e}ncias Naturais, Universidade Federal do Esp\'{i}rito Santo, Rodovia Governador M\'{a}rio Covas, Bairro Litor\^{a}neo, S\~{a}o Mateus, ES, 29932-540, Brazil}

\date{\today}
\begin{abstract}
We study the effects of quartic elasticity on the thermally activated motion of dipolar skyrmion chains in disordered media. For a purely quartic elastic line, thermal fluctuations generate an effective tension given exactly by ($\sigma_{\mathrm{eff}}=[\Gamma(1/4)/\Gamma(3/4)]\sqrt{\lambda_q k_BT}/a$), in agreement with stochastic simulations. At low driving forces, the chain exhibits aging, with a velocity that decays as ($v\sim t^{-\theta_{\mathrm{age}}}$). The associated logarithmic growth of activation barriers imposes an observability limit, ($U_0/k_BT\leq(1-\theta_{\mathrm{age}})\ln(t/\tau_0)$), which prevents direct measurements of the asymptotic creep exponent in the strong-pinning regime studied here. Equilibrium transfer-matrix calculations yield ($\zeta=0.67\pm0.01$) and ($\theta=0.34\pm0.01$), consistent with directed-polymer universality. No distinct quartic scaling regime is observed over the investigated length scales. These equilibrium exponents predict a creep exponent of ($\mu=0.26\pm0.01$) in the weak-collective-pinning regime, despite the nonharmonic microscopic elasticity.
\end{abstract}
\maketitle
\section{Introduction}
The motion of elastic interfaces in disordered media is governed by the competition between elasticity, pinning, and external forces, as in magnetic domain walls, vortex lattices, and charge-density waves~\cite{reichhardt2017rev,fisher1985,narayan1993}. At zero temperature, a pinned interface remains immobile below the depinning force $F_c$. At finite temperature, thermal activation allows motion below this threshold. In the weak-collective-pinning regime, the steady-state velocity at small driving forces follows the creep law~\cite{chauve2000,kolton2009}
\begin{equation}
v\sim\exp\!\left[-\frac{U_c}{k_BT}\left(\frac{F_c}{F}\right)^{\mu}\right],
\qquad \mu=\frac{2\zeta_{\rm eq}+d-2}{2-\zeta_{\rm eq}},
\label{eq:creep}
\end{equation}
\noindent
where $U_c$ is a characteristic energy barrier. The expression for $\mu$ applies to an interface with harmonic elasticity, internal dimension $d$, and equilibrium roughness exponent $\zeta_{\rm eq}$. For a one-dimensional line with short-range random-bond disorder, $\mu=1/4$.

Magnetic skyrmions provide a physical realization of elastic lines with a different form of transverse elasticity. These localized spin textures can form chains under suitable confinement~\cite{nagaosa2013,fert2017,lin2013,silva2026paper1}. In a chain of dipolar skyrmions, a small transverse displacement $\delta y$ changes the length of a radial bond initially at its equilibrium separation $r_{\rm eq}$ only to second order. The confinement energy of a skyrmion between two fixed neighbors is therefore~\cite{silva2026paper1}:
\begin{equation}
U_{\rm eff}(\delta y)=\frac{U''(r_{\rm eq})}{4r_{\rm eq}^2}(\delta y)^4
+\frac{\kappa_{\rm WLC}}{2r_{\rm eq}^2}(\delta y)^2,
\label{eq:quartic}
\end{equation}
\noindent
where $U(r)$ is the radial pair potential and $\kappa_{\rm WLC}$ is the bending stiffness. The quadratic contribution arises from bending, not from a bare line tension. The quartic energy per bond is $\lambda_q(\Delta y)^4/a^3$, with $a=r_{\rm eq}$ and $\lambda_q=U''(a)a/8$~\cite{SM}. Our previous work identified a crossover from approximately harmonic to quartic thermal fluctuations over a few bonds~\cite{silva2026paper1}. We subsequently investigated the collective depinning of these chains~\cite{silva2026paper2}. Here we extend the analysis to their thermally activated motion below the depinning threshold.

For a directed line with transverse displacement $u(x)$, the quartic elastic term in Eq.~\eqref{eq:quartic} gives an energy that scales as $b^{4\zeta-3}$ under the transformation $x\to bx$ and $u\to b^\zeta u$. A harmonic tension term scales as $b^{2\zeta-1}$ and, if present, dominates at large scales for $\zeta<1$. Although the bare quartic line has no such term, fluctuations of the local slope at finite temperature can generate an effective tension $\sigma_{\rm eff}(T)$. A Gaussian variational treatment predicts $\sigma_{\rm eff}\propto T^{1/2}$ when the lattice spacing sets the short-distance cutoff and $\sigma_{\rm eff}\propto T^{2/3}$ when bending sets that cutoff~\cite{SM}. This raises the question of whether the quartic term controls the roughness at intermediate length scales or whether the equilibrium scaling is already that of a line with tension.

The connection between equilibrium and creep follows from the scaling of the transverse excursion, $w(L)\propto L^\zeta$, and of the sample-to-sample free-energy fluctuations, $\Delta\mathcal{F}(L)\propto L^\theta$. Assuming that the activation barriers scale with the latter, the scaling argument for the creep law~\eqref{eq:creep} gives $\mu=\theta/(1+\zeta-\theta)$~\cite{chauve2000}. For the one-dimensional directed-polymer universality class, $\zeta=2/3$ and $\theta=1/3$~\cite{HuseHenley1985,KPZ1986}. These are the expected asymptotic equilibrium exponents for the local convex elasticity considered here at finite temperature. By contrast, a Flory estimate that
retains only the bare quartic energy gives $\zeta_F=7/9$ and $\theta_F=1/9$, corresponding to $\mu\simeq1/15$~\cite{SM}. We use this approximate scaling scenario as a reference when examining finite-length behavior.

\begin{table*}[t]
\caption{The two creep scenarios and their signatures (derivations in the Supplemental Material~\cite{SM}), with the outcome of each test. $e\equiv d\ln\sigma_{\rm eff}/d\ln T$. The predictions in columns~2 and~3 are those of the bare quartic line; for the scalar chain, with $n_{\rm eff}\simeq2.6$, the calibrated scenario-A roughness is $\simeq0.74$ against $2/3$ (Sec.~\ref{sec:roughness}), and the chain is tested by the exact method of Sec.~\ref{sec:tm}.}
\label{tab:scenarios}
\begin{ruledtabular}
\begin{tabular}{lccl}
 & Scenario A & Scenario B & outcome \\
 & (bare quartic) & (emergent tension) & \\
\hline
emergent $\sigma_{\rm eff}(T)$ & absent & $\propto T^{e}$ & B: $e=0.495$ vs.\ $1/2$ predicted (Sec.~\ref{sec:roughness}) \\
equil.\ roughness $\zeta_{\rm eq}$ & $7/9\simeq0.78$ & $2/3$ & B: $0.67\pm0.01$ to $L=2048$ (Sec.~\ref{sec:tm}) \\
transverse statistics & non-Gaussian & Gaussian & locates $L^{*}$ only (Sec.~\ref{sec:crossover}); not discriminating \\
creep exponent $\mu$ & $\approx1/15$ & $1/4$ & B: $0.26\pm0.01$ (Sec.~\ref{sec:tm}); not by dynamics (Sec.~\ref{sec:creep}) \\
threshold $F_c(T)$ & --- & $\propto T^{-e/3}$ & not testable: threshold dependent (Sec.~\ref{sec:depin}) \\
barrier $U_c/k_BT$ & --- & $\propto T^{-(1-e/3)}$ & B: $T^{1/18}$ shift in equilibrium (Sec.~\ref{sec:tm}); dynamics inconclusive \\
\end{tabular}
\end{ruledtabular}
\end{table*}

In this work, we investigate the thermal elasticity and driven dynamics of skyrmion chains using overdamped stochastic simulations. We first isolate the contribution of the quartic term by considering a line without bending, for which the thermally generated tension can be calculated analytically. In the disordered system, we find aging at low driving forces and derive a limit on the activation barriers accessible to direct simulations. We then use equilibrium transfer-matrix calculations to determine the roughness and free-energy fluctuation exponents of the quartic line and of the scalar
chain with bending. These results provide a prediction for the creep exponent in the weak-collective-pinning regime, rather than a direct measurement in the strong-pinning regime used for the driven simulations.

\section{Model and methods}
\subsection{Dynamics and interactions}
Each skyrmion is treated as a rigid particle at position $\bm{R}_i(t)$ obeying the stochastic Thiele equation~\cite{thiele1973,lin2013}:
\begin{equation}
\bm{G}\times\dot{\bm{R}}_i+\alpha_D\dot{\bm{R}}_i=\bm{F}_i
+\bm{\xi}_i(t),
\label{eq:thiele}
\end{equation}
\noindent
with gyrovector $\bm{G}=G_z\hat{\bm z}$, damping $\alpha_D=1.1$, $\bm{F}_i$ the sum of the interaction, pinning and driving forces, and Langevin noise $\bm{\xi}_i$ with $\langle\xi_i^{a}(t)\xi_j^{b}(t')\rangle=2\alpha_Dk_BT\, \delta_{ij}\delta^{ab}\delta(t-t')$. Throughout this work we take the overdamped limit $G_z=0$, in which Eq.~\eqref{eq:thiele} reduces to Langevin dynamics with mobility $1/\alpha_D$. The gyrotropic term is nondissipative and does not alter the Boltzmann distribution, so the generated tension, virial weights, and equilibrium exponents obtained by transfer matrix are independent of $G_z$. Only the results for the driven dynamics (Secs.~\ref{sec:depin}--\ref{sec:viability}) would be affected by the skyrmion Hall angle, $\arctan(G_z/\alpha_D)\simeq85^{\circ}$ for the $G_z=4\pi$ of the physical chain~\cite{silva2026paper2}. The drive is a uniform force $F$ per skyrmion along $+\hat{\bm y}$, transverse to the chain axis. Neighboring skyrmions interact through the bi-exponential pair potential $U^{\rm pair}(r)=B_{\rm rep}e^{-r/\delta}-C_{\rm att}e^{-r/\lambda}$, whose
parameters are obtained at each field from atomistic Landau--Lifshitz--Gilbert relaxation of two skyrmions in [Co/Ni]$_5$ multilayers~\cite{silva2026paper1}. We consider three models: the scalar chain is the directed-line model in which the transverse coordinate $y_i$ fluctuates on a fixed lattice $x_i=i\,r_{\rm eq}$ with the quartic-plus-bending elasticity of Eq.~\eqref{eq:quartic} [$\lambda_q=U''(r_{\rm eq})r_{\rm eq}/8=0.0573\,J_1/{\rm nm}$ and $\kappa_{\rm WLC}=1.19\,J_1$ at $B=35$~mT]; in the scalar model the transverse coordinate obeys the $y$ component of the overdamped
Eq.~\eqref{eq:thiele}, $\alpha_D\dot y_i=F_{i,y}+\xi_{i,y}$. The bare quartic line is the scalar chain with the bending term switched off. The 2D chain is the full two-dimensional bi-exponential chain.
Comparison of the scalar and 2D chains tests the validity of the chain-to-line reduction. The reduction reproduces the exponents quantitatively but not the magnitude of the generated tension (Sec.~\ref{sec:sigma}). For reference, the harmonic line of the standard theory has bond energy $\tfrac{\sigma}{2}\Delta y^2/a$. Throughout, clean means without disorder. Energies are in $J_1=2.0\times10^{-20}$~J, lengths in nm, and time in units of $\alpha_D\,{\rm nm}^{2}/J_1$; $k_BT=0.207\,J_1$ at $T=300$~K.

The rigid-particle approximation assumes that a skyrmion responds to a pinning well by displacing rather than deforming. Atomistic Landau-Lifshitz-Gilbert simulations at the calibration used here ($V_0=0.5D_e$) support this approximation for an isolated skyrmion, whose depinning threshold agrees with that of the rigid-particle model to within $2\%$. In a driven chain, however, a skyrmion held by a well can be stretched by its neighbors until its core collapses, removing one skyrmion from the chain. In three disorder realizations at zero temperature skyrmion loss occurred in one realization at every force examined, down to $0.14f_{\rm max}$, below the range of the campaign reported here ($F\le0.23f_{\rm max}$, with $f_{\rm max}=V_0e^{-1/2}/\sigma_{\rm pin}$ the peak force of one well). Reducing the drive delayed the collapse rather than preventing it. The associated bond extension, $\simeq1.6\,r_{\rm eq}$, costs only $\simeq5\,k_BT$ in pair-potential energy $U^{\rm pair}$ at $300$~K, so finite temperature is not expected to prevent collapse. Thermal stretching alone does not anchor the core; collapse requires a skyrmion trapped in a well while its neighbor pulls on it. A chain of fixed length is therefore an idealization of the physical system in this pinning potential. The model studied here does not allow skyrmion loss.

\subsection{Disorder and protocol}
Disorder is a frozen array of attractive Gaussian wells, $V^{\rm pin}(\bm r)=-V_0\sum_k\exp[-|\bm r-\bm r_p^{(k)}|^2/2\sigma_{\rm pin}^2]$. We use the calibration of the companion depinning study~\cite{silva2026paper2}: $V_0=0.5D_e=1.535\,J_1$, with $D_e=-U^{\rm pair}(r_{\rm eq})=3.07\,J_1$
the depth of the pair potential, $\sigma_{\rm pin}=0.3r_{\rm eq}=7.35$~nm, and an areal coverage $\eta_{\rm pin}\approx11.8\%$, giving $k_BT/V_0=0.135$: the same thermally rounded regime as Ref.~\cite{silva2026paper2}. Chains of $N=1024$ skyrmions with periodic boundary conditions are integrated with a stochastic Heun scheme ($\Delta t=0.02$) over six temperatures $k_BT=0.120$--$0.352$. The driven
campaign reported in Secs.~\ref{sec:creep}--\ref{sec:aging} comprises 178 independent runs of $5\times10^{8}$ steps each ($10^{7}$ time units), totaling $9.3$ GPU-days.

We validate the numerical method using two tests. (i)~In a clean harmonic line (a tension line without disorder) the measured structure factor $\langle|u_q|^2\rangle$ of the transverse displacement (with $u_q$ the Fourier amplitude of mode $q$) agrees with the equipartition result, $\langle|u_q|^2\rangle=k_BT/(\sigma q^2+\kappa q^4)$: a two-parameter fit of the full discrete Brillouin-zone dispersion recovers the input tension and bending to $<0.5\%$, provided the longest-wavelength modes are initialized at their equilibrium amplitude, since their relaxation time exceeds the accessible simulation time. (ii)~The recovered tension is stable under halving of $\Delta t$ ($<1.5\%$). Structure factors are measured with bootstrap errors over $50$ disorder realizations in the equilibrium campaign, $3$ seeds per point in the driven campaign, and a single clean realization without disorder. We report the number of realizations for each measurement. The equilibrium exponents of the disordered line are calculated separately using the exact transfer-matrix method (Sec.~\ref{sec:tm}).
\section{Results}
\subsection{Emergent tension from quartic elasticity}\label{sec:sigma}
\begin{figure}[t]
\includegraphics[width=\columnwidth]{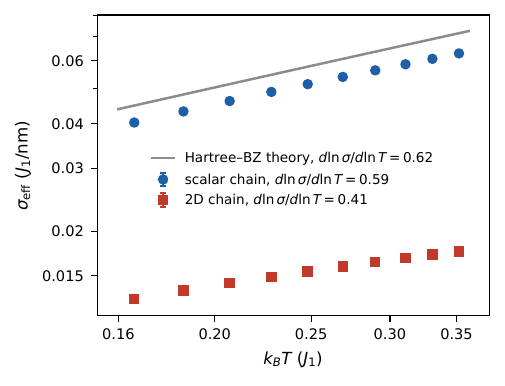}
\caption{Emergent effective tension $\sigma_{\rm eff}(T)$ of the clean scalar chain (blue) and the 2D chain (red), versus the Hartree-Brillouin-zone prediction (grey line, exponent $0.62$). Statistical error bars from the dispersion fit are smaller than the symbols. The exponents in the key are those of the ten-point fit shown; the window-systematic estimate of the text is $0.60\pm0.02$ for the scalar chain, in the marginal window between the lattice ($1/2$) and bending ($2/3$) limits. The 2D chain lies a factor $3.1$--$3.6$ below the scalar chain, with the softer exponent $0.41$.}
\label{fig:sigma}
\end{figure}

We first establish, in the clean system at zero drive, that a tension is generated thermally. Figure~\ref{fig:sigma} shows the effective tension $\sigma_{\rm eff}(T)$ obtained by fitting the measured structure factor $\langle|u_q|^2\rangle$ over the full discrete Brillouin zone with the two-parameter equipartition form $k_BT/(\sigma q^2+\kappa q^4)$, for both the scalar chain and the 2D chain: the tension is read off the long-wavelength modes of the line itself. For the scalar chain $\sigma_{\rm eff}$ rises from $0.040$ to $0.063\,J_1/{\rm nm}$ over the temperature range, with
\begin{equation}
\frac{d\ln\sigma_{\rm eff}}{d\ln T}=0.60\pm0.02 .
\end{equation}
\noindent
The quoted uncertainty is dominated by the systematic choice of fitting window rather than by statistics: fitting all modes gives $0.596$, the window $k=20$--$100$ gives $0.610$, and $k=100$--$341$ gives $0.613$, while the poorly equilibrated longest modes ($k=1$--$20$) give $0.439$ and are excluded. Excluding the poorly equilibrated modes brings the exponent closer to the Hartree value.

A discrete self-consistent (Hartree) calculation in the Brillouin zone~\cite{SM} gives $0.62$. The Hartree self-consistency admits two limiting regularizations, $\sigma_{\rm eff}\propto T^{1/2}$ (lattice) and $\propto T^{2/3}$ (bending)~\cite{SM}; for the chain parameters the bending length is marginal, $\ell_\kappa/a\approx0.97$, and the measured exponent falls between the two limits, separated from them by $5\sigma$ and $3\sigma$ respectively. The amplitude ratio $\sigma_{\rm eff}/\sigma_{\rm BZ}$ also depends on the fitting window, ranging from $0.89$ (all modes) to $1.20$ ($k\le8$); we therefore base the comparison on the less window-sensitive exponent. The emergence of a nonzero, temperature-dependent tension and the agreement with the Hartree exponent support scenario~B. The 2D chain also develops a tension, with a smaller exponent ($0.41$) and an amplitude a factor $3.1$--$3.6$ below that of the scalar chain ($0.013$--$0.018\,J_1/{\rm nm}$ over the same range): the chain-to-line reduction captures the mechanism and, as Sec.~\ref{sec:tm} shows, the exponents, but not the magnitude of the generated tension, which in the 2D chain is softened by the longitudinal degrees of freedom that are fixed in the scalar model.

Bending carries about $70\%$ of the transverse elastic energy (Sec.~\ref{sec:roughness}), consistent with an exponent between the two limiting regularizations. On the bare quartic line, where the lattice is the sole regulator, we obtain $0.495$ compared with the theoretical value of $1/2$.

\subsection{The quartic-to-tension crossover}\label{sec:crossover}
\begin{figure}[t]
\includegraphics[width=\columnwidth]{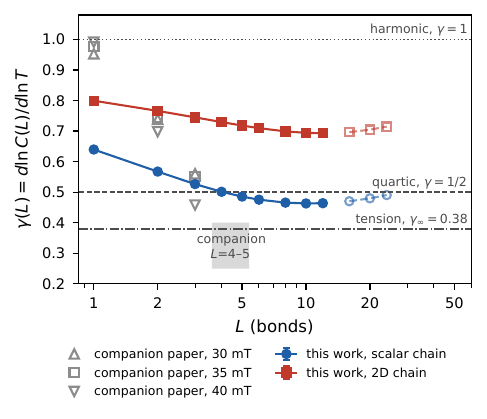}
\caption{Scale-dependent thermal exponent $\gamma(L)$ bridging the two papers. Open grey symbols: harmonic$\to$quartic crossover measured in Ref.~\cite{silva2026paper1} at the same field, $B=35$~mT. Filled symbols: this work (scalar chain, blue; 2D chain, red), extending the sequence into the tension-dominated regime; the measured minimum is $\gamma=0.463$ at $L\simeq10$, below $1/2$ and in the direction of $\gamma_\infty=0.38$ (dash-dotted) without reaching it. Open points ($L\ge16$) are affected by long-mode equilibration and are excluded from the analysis; the curve's upturn beyond $L=12$ lies in that range, which is why the crossing is read as a locator of $L^{*}$ rather than as a convergence.}
\label{fig:gamma}
\end{figure}

The effect of the emergent tension depends on the length scale. Figure~\ref{fig:gamma} shows the scale-dependent thermal exponent $\gamma(L)=d\ln C(L)/d\ln T$, with $C(L)=\langle[\,y_{i+L}-y_i\,]^{2}\rangle$ the transverse correlator, the same observable whose harmonic$\to$quartic crossover was reported in Ref.~\cite{silva2026paper1}. Taken together, the two datasets show how the thermal exponent changes with length scale. At the single-bond scale, $\gamma\approx 1$, consistent with harmonic confinement. Near $L=2$--$4$, $\gamma\approx1/2$, as expected for quartic confinement. For the scalar chain, $\gamma(3)=0.53$, close to $0.55$ at the same field ($0.46$--$0.56$ over its three fields). At larger scales, $\gamma$ falls below $1/2$ and reaches a minimum of $0.463$ near $L\simeq 10$, closer to the Hartree prediction $\gamma_\infty=1-0.62=0.38$. We use this crossing to estimate $L^{*}$. The minimum lies only $0.037$ below $1/2$, and the curve rises again beyond $L=12$, where incomplete equilibration of long-wavelength modes affects the results. The measurement therefore locates the onset of the crossover but does not establish convergence to $\gamma_\infty$.

The dip of $\gamma$ below $1/2$ that Ref.~\cite{silva2026paper1} observed at $L=4$--$5$ and attributed to potential saturation is reproduced by our saturation-free scalar chain, identifying
it (at least in part) as the onset of the emergent-tension regime.

The kurtosis ratio $g(L)=\langle m^4\rangle/(3\langle m^2\rangle^2)$ of the transverse increments $m=y_{i+L}-y_i$ (unity for a Gaussian; for a single purely quartic bond, $\Gamma(5/4)\Gamma(1/4)/[3\Gamma(3/4)^{2}]=0.729$) shows a similar crossover: $g(1)=0.83$, between the quartic and the Gaussian values, consistent with bending accounting for about $70\%$ of the elastic energy. The ratio increases monotonically to $g\simeq0.98$ by $L\simeq50$, close to the value for the harmonic control. Both diagnostics place the crossover at
\begin{equation}
L^{*}\simeq10\text{--}30\ \text{bonds}.
\end{equation}
\noindent
Both observables locate the scale beyond which the transverse statistics are those of a tension line. They do not by themselves discriminate between the scenarios: without bending the bond increments are independent, so the central limit theorem makes the statistics Gaussian at large $L$ whatever the bond potential. Their role is to fix $L^{*}$, the scale at which a window of scenario~A, if it existed, would have to close (Sec.~\ref{sec:tm}).

\subsection{Quartic fraction of the chain, and the emergent tension of the bare
quartic line}\label{sec:roughness}

The predictions in Table~\ref{tab:scenarios} for the bare quartic line assume that the transverse elasticity is governed by the quartic term of Eq.~\eqref{eq:quartic}. We test this assumption for the scalar chain. In the scalar model the logged elastic energy is the quartic term alone, so the generalized virial theorem applied to $H=H_{\rm bend}+H_{\rm quart}$, with the bending term quadratic and the other quartic in the same variables,
\begin{equation}
2\langle H_{\rm bend}\rangle+4\langle H_{\rm quart}\rangle=Nk_BT ,
\label{eq:virial}
\end{equation}
\noindent
turns the ratio $\langle E_{\rm el}\rangle/(Nk_BT)$ into a measurement of the quartic virial weight $f\equiv4\langle H_{\rm quart}\rangle/(Nk_BT)$ with no adjustable parameter: $f=1$ for a purely quartic line, $f=0$ for a purely harmonic one. In the clean system at zero drive, where Eq.~\eqref{eq:virial}
is exact, we measure $f=0.412$, $0.436$, $0.456$, $0.474$ and $0.496$ at $k_BT=0.166$, $0.207$, $0.248$, $0.290$ and $0.352$. Note that $f$ is a virial weight, not an energy fraction: by Eq.~\eqref{eq:virial} the quartic term holds $\langle H_{\rm quart}\rangle=fNk_BT/4$ and bending $\langle H_{\rm bend} \rangle=(1-f)Nk_BT/2$, so that bending carries $2(1-f)/(2-f)=67$--$74\%$ of the transverse elastic energy. This result is consistent with the estimate $\ell_\kappa/a\approx0.97$.

To compare the two scenarios for the scalar chain, we write the effective degree of homogeneity as $n_{\rm eff}=4/(2-f)$, so that $n_{\rm eff}\langle H\rangle=Nk_BT$, recovering $2$ for a harmonic line and $4$ for a quartic one. Over the temperature range considered, we obtain
$n_{\rm eff}=2.52$--$2.66$. Alternatively, $n_{\rm eff}$ is the energy-weighted mean degree, $2b+4(1-b)$ with $b$ the bending energy fraction above. Using these values in the Flory estimate for scenario~A~\cite{SM}, $\zeta_F(n)=(2n-1)/(2n+1)$, yields $\zeta_F=0.669$--$0.684$, close to the value $2/3$ predicted by scenario~B.

\begin{figure}[t]
\includegraphics[width=\columnwidth]{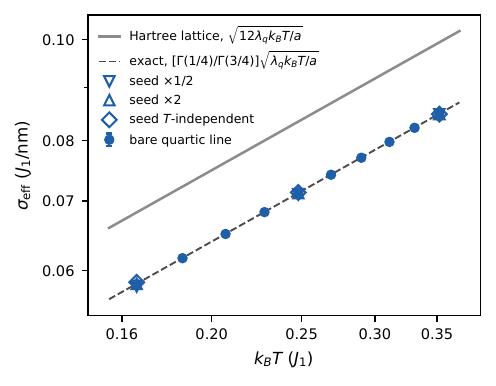}
\caption{The bare quartic line: emergent tension against the parameter-free Hartree lattice prediction $\sigma_{\rm eff}=\sqrt{12\lambda_qk_BT/a}$ (solid line) and the exact result of Eq.~\eqref{eq:exact} (dashed). The ten temperatures give an exponent of $0.500$, the temperature-independent seed
$0.495$, against $1/2$; the measurement lies a constant factor $0.854$ below the Hartree line, which is the exact ratio $\Gamma(1/4)/[\sqrt{12}\,\Gamma(3/4)]=0.8541$. Statistical error bars are smaller than the symbols. Open symbols: seed-control runs with initial amplitudes differing by a factor of four, including a temperature-independent seed.}
\label{fig:pure}
\end{figure}

The Flory estimate gives $3/5$ at $n=2$, below the exact directed-polymer value of $2/3$~\cite{SM}. For a consistent comparison, we apply to $\zeta$ the same type of calibration used for $\mu$ ($0.07$--$0.15$ rather than the uncorrected $1/15$). The apparent agreement of the uncorrected Flory estimate with $2/3$ is therefore misleading. Treated consistently, scenario~A predicts $0.735$--$0.750$ (additive calibration) or $0.743$--$0.759$ (multiplicative) for the chain against $2/3$ for scenario~B,
that is $\Delta\zeta=0.07$--$0.09$ across the temperature range and the two calibration schemes: about eight times further apart than the raw comparison suggests. The equilibrium exponents of the scalar chain are calculated directly in Sec.~\ref{sec:tm}. To isolate the contribution of quartic elasticity to the tension, we remove the bending term (Fig.~\ref{fig:pure}). With bending removed the lattice is the sole ultraviolet regulator, and the Hartree closure then carries no free parameter: $\sigma_{\rm eff}=\sqrt{12\lambda_qk_BT/a}$, an exponent of exactly $1/2$. An exact expression for the tension can be derived for this line. Without bending the bond increments $\Delta y$ are independent, each weighted by $\exp(-\lambda_q\Delta y^{4}/a^{3}k_BT)$, so that $\langle\Delta y^{2}\rangle=(a^{3}k_BT/\lambda_q)^{1/2}\,\Gamma(3/4)/\Gamma(1/4)$ and, with $\langle y_L^{2}\rangle=L\langle\Delta y^{2}\rangle\equiv k_BT\,La/\sigma_{\rm eff}$,
\begin{equation}
\sigma_{\rm eff}=\frac{\Gamma(1/4)}{\Gamma(3/4)}\sqrt{\frac{\lambda_qk_BT}{a}}
=2.9587\sqrt{\frac{\lambda_qk_BT}{a}} ,
\label{eq:exact}
\end{equation}
\noindent
exactly $T^{1/2}$, with a prefactor $\Gamma(1/4)/[\sqrt{12}\,\Gamma(3/4)]=0.8541$ times the Hartree one~\cite{SM}. Over ten temperatures we measure $\frac{d\ln\sigma_{\rm eff}}{d\ln T}=0.495$, with the measured-to-Hartree amplitude ratio constant at $0.854$ to four decimal places across a factor $2.1$ in temperature: the simulation reproduces Eq.~\eqref{eq:exact} to four digits ($0.05827$, $0.07123$ and $0.08486$ against $0.05830$, $0.07126$ and $0.08489$ at $k_BT=0.166$, $0.248$ and $0.352$). The Gibbs--Bogoliubov closure overestimates the exact tension by $17\%$. The sign of this discrepancy is consistent with the Gaussian approximation to the quartic term. Because these runs seed the long-wavelength modes at an amplitude that itself scales as $T^{1/2}$, we verified that the exponent is not an artifact of the initial condition: repeating three temperatures with seeds at
half and twice the nominal seeding amplitude, and with a temperature-independent seed, changes $\sigma_{\rm eff}$ by $0.5\%$ although the seeds differ by a factor of four, and the temperature-independent seed returns the same exponent. The range of seeded amplitudes brackets the Hartree value, supporting the conclusion that the measured tension is independent of the initial amplitudes tested.

\subsection{Depinning threshold}\label{sec:depin}
The operational depinning threshold $F_c(T)$, defined as the drive at which the mobility reaches $50\%$ of the free-flow value, decreases monotonically from $0.039$ to $0.028$ as $k_BT$ increases from $0.166$ to $0.352$, with $d\ln F_c/d\ln T=-0.44\pm0.03$ at that threshold. The exponent is strongly threshold dependent: it runs from $-0.68$ to $-0.26$ as the defining mobility ratio is moved from $0.2$ to $0.8$. The value $F_c(0.207)=0.036$ coincides with the chain threshold of the companion depinning study~\cite{silva2026paper2}, and the velocity-force exponent $\beta=0.65$--$0.86$ confirms genuine depinning rather than linear flow. This operational threshold includes thermal rounding~\cite{bustingorry2008}, as characterized in Ref.~\cite{silva2026paper2} at $k_BT/V_0\approx0.14$. None of the threshold definitions considered here allows a direct comparison with the intrinsic predictions $T^{-1/6}$ or $T^{-2/9}$ of Table~\ref{tab:scenarios}. $F_c(T)$ is used in what follows as an operational scale for reporting forces, not as a test of either scenario.

\subsection{\texorpdfstring{Direct estimates of the creep exponent}{Direct estimates of the creep exponent}}\label{sec:creep}
We evaluate $v(F,T)$ at six temperatures $k_BT=0.120$--$0.352$ and forces spanning $F/F_c=0.05$--$0.80$, three disorder realizations per point. None of the three analyses specified in advance resolves the asymptotic creep exponent in this parameter range.

We first estimate the creep exponent by scanning fixed values of $\mu$ in the fit $\ln v=c_0-c_1F^{-\mu}$. For each $\mu$, the fit is linear in $c_0$ and $c_1$, and the width of the $\chi^2$ parabola provides an estimate of the uncertainty. At five of the six temperatures, $\chi^2(\mu)$ is monotonic over the scan range, with its minimum at the boundary. The exponent therefore remains undetermined at these temperatures. At the remaining temperature we obtain $\mu=0.07\pm0.42$, an error bar that covers both scenario~A ($\approx1/15$) and scenario~B ($1/4$) and most values in between. With four to five points spanning a factor $\sim2$ in force, the two- and three-parameter forms considered cannot be distinguished by the data.

\begin{figure*}[t]
\includegraphics[width=\textwidth]{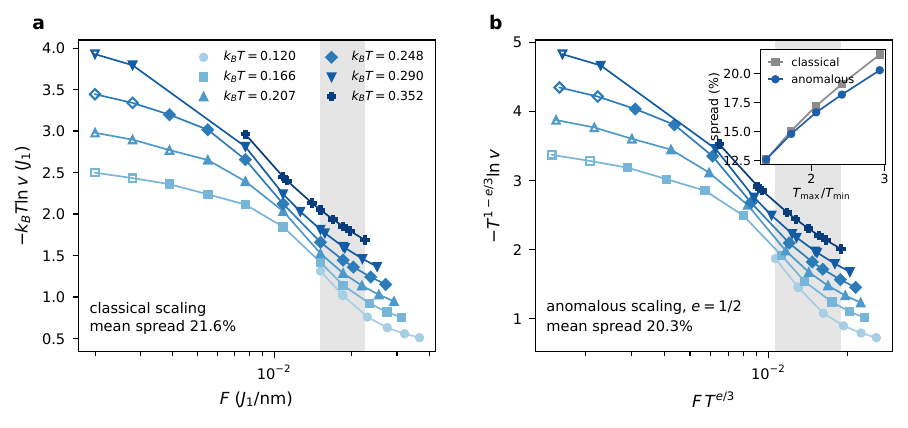}
\caption{The two scaling collapses of the creep campaign, classical (left) and anomalous (right), over six temperatures. Neither superimposes the curves: the mean relative spread over the common range in $X$ is $21.6\%$ and $20.3\%$ respectively, evaluated at the lattice value $e=1/2$ (at the Hartree value $e=0.62$ the anomalous spread is $19.9\%$); the ratio, $1.07$--$1.08$, is to be compared with the discrimination threshold of $3$ fixed in advance. Inset: the spread grows monotonically with the temperature lever arm, the signature of a wrong scaling form rather than of noise.}
\label{fig:collapse}
\end{figure*}

We then compare the classical collapse [$X=F$, $Y=-\ln v\,k_BT$] against the anomalous one [$X=F\,T^{e/3}$, $Y=-\ln v\,T^{1-e/3}$, evaluated at the Hartree value $e=0.62$], using as figure of
merit the mean relative vertical spread between the temperature curves over the common range in $X$, evaluated only on points that pass a creep criterion. This criterion, and the decision rule attached to it, were specified in advance of the analysis, before the full dataset existed. With all six temperatures the anomalous collapse gives a spread of $19.9\%$ and the classical one $21.6\%$, a ratio of $1.08$ (Fig.~\ref{fig:collapse}), against a discrimination threshold of $3$ fixed in advance. The improvement for the anomalous form is insufficient to distinguish the two predictions. The conclusion is insensitive to the choice of $e$: the same metric evaluated at the lattice value $e=1/2$ gives $20.3\%$ and a ratio of $1.07$. The spread is stable under trimming $10\%$ or $20\%$ from the edges of the common range, so it is not an artifact of the fit window.

The quality of the collapse decreases monotonically as the temperature range increases: restricted to the three central temperatures (a factor $1.5$ in $T$) the spread is $9.6\%$ and $11.0\%$; over all six (a factor $2.9$) it is $19.9\%$ and $21.6\%$. The lowest temperature, $k_BT=0.120$, was included to increase the expected $T^{1/6}$ separation between the scenarios, but its inclusion increases the spread. Neither scaling form describes the data over the full temperature range.

We also examine the temperature dependence of the activation barrier without assuming its functional dependence on $F$. At fixed absolute force, the Arrhenius plot of $\ln v$ against $1/k_BT$ gives the barrier. Writing $\ln v=c_0-c_1T^{-p}$, a temperature-independent barrier (scenario~A) gives $p=1$, while scenario~B has $U_c/k_BT\propto T^{-(1-e/3)}$~\cite{SM}---that is, the reduced barrier grows more slowly than $T^{-1}$, because the tension that sets it weakens as the temperature falls. Including the accompanying drift of $F_c$ at fixed absolute force, this gives $p=1-(e/3)(1-\mu)$, or $p\simeq0.85$ for $e=0.62$ and $\mu=1/4$. The predicted difference is $\Delta p\simeq0.15$, with a smaller exponent for scenario~B.

We fit $p$ freely. At the two forces where all six temperatures are available the fitted values agree within their uncertainties, $p=1.490\pm0.071$ and $1.519\pm0.081$; both exceed the predictions, by $6.9\sigma$ from scenario~A and $9.1\sigma$ from scenario~B. The fitted exponent is sensitive to the temperature range. Refitting on the four central temperatures common to all forces, or dropping only the coldest point, moves $p$ across $0.76$--$1.74$ over nine determinations (three windows, four forces), a standard deviation of $0.30$ against statistical errors of
$0.07$--$0.48$; the uncertainty obtained from the six-temperature fits is strongly influenced by the lowest-temperature point. That systematic, $0.30$, is twice the $0.15$ that separates the predictions: the Arrhenius analysis does not discriminate between the scenarios within this temperature and force range.

The model $p=1$ has $R^2=0.9896$ on the same data. Despite the high $R^2$, the weighted $\chi^2$ ($48.1$ at $p=1$ against $3.5$ with $p$ free) shows that the model with $p=1$ is inconsistent with the data within the estimated uncertainties.

\subsection{\texorpdfstring{Activation barriers and aging}{Activation barriers and aging}}\label{sec:aging}
The magnitude of the activation barriers helps explain these results. The Arrhenius analysis of Sec.~\ref{sec:creep} gives $U/k_BT$ between $1.6$ and $8.3$ over the whole accessible window---at the hottest temperature and largest force, less than two. Thermally activated creep is defined by $U/k_BT\gg1$, and the regime in which the asymptotic exponents of Eq.~\eqref{eq:creep} are meaningful is conventionally taken to be $U/k_BT\sim10$--$50$. The stationary velocities are obtained in the weakly activated crossover below threshold rather than in the asymptotic creep regime. This explains why the scaling analyses do not resolve $\mu$.

\begin{figure}[t]
\includegraphics[width=\columnwidth]{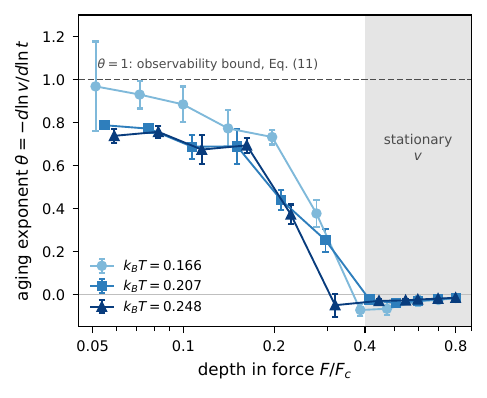}
\caption{Aging exponent $\theta=-d\ln v/d\ln t$, equal by Eq.~\eqref{eq:theta} to the reduced barrier-growth coefficient $A/k_BT$, versus depth in force, at three temperatures ($3$ disorder seeds per point, error bars the standard error over seeds). $\theta\to0$ at $F/F_c\gtrsim0.4$ (shaded), where the velocity is stationary and the barrier is only a few $k_BT$; $\theta\to1$ as $F/F_c\to0.05$, where the barrier is finally large. The dashed line $\theta=1$ is the observability boundary of Eq.~\eqref{eq:bound}: above it, brute-force dynamics never converges.}
\label{fig:theta}
\end{figure}

At lower forces, the activation barriers increase, but the dynamics becomes nonstationary. Below $F/F_c\approx0.3$ the velocity stops being stationary and decays as a power of the time since the drive was switched on, without saturating over the accessible decade. Within an activated description, this decay corresponds to barrier growth: with $U(t)=U_0+A\ln(t/\tau_0)$, where $\tau_0$ is the microscopic attempt time, the activated velocity is
\begin{equation}
v\sim e^{-U(t)/k_BT}=e^{-U_0/k_BT}\,(t/\tau_0)^{-A/k_BT},
\end{equation}
\noindent
which relates the measured decay exponent to the reduced barrier-growth coefficient,
\begin{equation}
\theta\equiv-\frac{d\ln v}{d\ln t}=\frac{A}{k_BT},
\label{eq:theta}
\end{equation}
\noindent
where $\theta$ is estimated from local slopes in logarithmically spaced time windows. Figure~\ref{fig:theta} shows the result. At $k_BT=0.166$, $\theta$ rises from $-0.07$ at $F/F_c=0.39$ (stationary, the control) through $0.38$, $0.73$, $0.77$, $0.88$ and $0.93$ to $0.97$ at $F/F_c=0.05$; the two higher temperatures show the same shape, saturating near $0.75$--$0.79$. The exponent increases as $F/F_c$ decreases at each temperature. It also depends on temperature: at fixed $F/F_c \approx 0.3$ the exponent falls from $0.54$ at $k_BT=0.120$ to zero above $k_BT=0.248$, so a comparison at fixed absolute force conflates the two effects and must be avoided. Large barriers occur at small $F/F_c$, where $\theta$ approaches unity and the velocity remains nonstationary. Within the range of forces and times investigated, no stationary velocity is obtained in the regime of large activation barriers.

To examine whether the aging results from the flat initial condition, we also performed simulations with pre-equilibration. At $k_BT=0.248$ and $F/F_c=0.23$, three disorder realizations were run under a two-phase protocol: $5\times10^{6}$ time units at $F=0$ in the same landscape before the drive is switched on. Compared with the standard protocol on the same seeds, time counted from the switch-on. The velocity decays as $t^{-0.35}$ in the two-phase runs and as $t^{-0.36}$ in the standard ones, with amplitudes equal to $2\%$ at every age sampled: pre-equilibration does not remove the aging observed after the drive is applied.

\begin{figure*}[t]
\includegraphics[width=\textwidth]{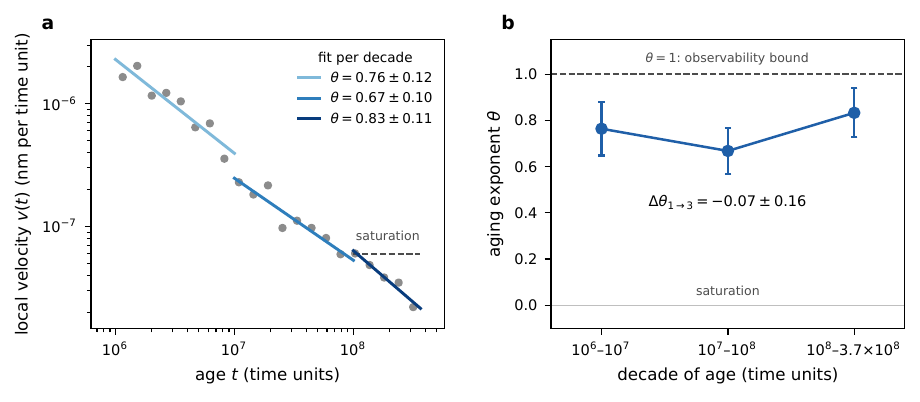}
\caption{Direct test for saturation of the barrier growth, in the extended run at $F/F_c=0.07$ and $k_BT=0.166$ ($3.7\times10^{8}$ time units, $37$ times the standard run). (a)~Local center-of-mass velocity (mean over $64$ replicas of the same disorder realization) in eight logarithmically spaced windows per decade of age, with a power-law fit in each decade; a barrier that stopped growing would
flatten the curve onto the dashed line. (b)~The resulting $\theta$ per decade. Disorder realization and thermal history are held fixed, since all three decades come from the same run, so the comparison is free of the $\pm0.07$ seed-to-seed scatter of the campaign. The change from the first to the third decade is
$-0.07\pm0.16$: over two and a half decades of age no saturation is detected, and $\theta$ stays far from the value that a steady state would require.}
\label{fig:sat}
\end{figure*}

To test for saturation of the barrier growth (Sec.~\ref{sec:viability}), we extended a single run at $F/F_c=0.07$, the lowest force at which the velocity is still resolvable, to $3.7\times10^{8}$ time units---$37$ times the standard run, covering two and a half decades of age. Measured within that one run, so that disorder realization and thermal history are held fixed, on a single grid of eight logarithmic windows per decade, the aging exponent per decade is $\theta=0.76\pm0.12$,
$0.67\pm0.10$ and $0.83\pm0.11$ (Fig.~\ref{fig:sat}), and $0.80\pm0.03$ over the full run. The change from the first decade to the third is $-0.07\pm0.16$: no saturation is detected over two and a half decades, compared with one decade in the standard runs.

The extended run samples a single disorder realization, whereas the standard runs have a seed-to-seed scatter of $\pm0.07$. Moreover, the third-decade exponent, which covers only $0.56$ decade, moves between $0.63$ and $1.03$ with the choice of fitting windows, so the per-decade values should not be interpreted to a precision better than $\pm0.2$. The companion control at $F/F_c=0.21$ was not run, the extension having been stopped at $36\%$ of its planned length. Over the range
accessible to us the barrier growth shows no sign of slowing, and a saturation, if it exists, lies beyond $3.7\times10^{8}$ time units. The pinning regime also limits the interpretation of these results. The disorder calibration used in the companion depinning study~\cite{silva2026paper2} places the chain in the strong-pinning regime, with a Labusch parameter of $14.3$ and a Larkin length of $2.4$ pin spacings. Equation~\eqref{eq:creep} is derived in the opposite limit. Its exponent follows from an equilibrium roughness obtained by treating the disorder as a smooth random potential, averaged over the many wells contained in a Larkin domain; with $L_c$ of order two pin spacings no such averaging occurs, and the chain is held by individual wells. The weak-collective-pinning assumption of Eq.~\eqref{eq:creep} is therefore not satisfied. The inability to determine $\mu$ applies to the parameter range studied here, where the conventional asymptotic law may not apply. A direct test of that law would require a weak-collective-pinning calibration of the model.

\subsection{\texorpdfstring{Observability of activation barriers}{Observability of activation barriers}}\label{sec:viability}
We can quantify the effect of aging on the accessible activation barriers. The argument is not specific to skyrmions. An activated event is observable within a run only if the time to cross the barrier at age $t$ is shorter than $t$ itself. With $\tau(t)=\tau_0e^{U_0/k_BT}t^{\theta}$ from Eq.~\eqref{eq:theta}, the condition $\tau(t)\le t$ reads
\begin{equation}
\frac{U_0}{k_BT}\;\le\;(1-\theta)\,\ln\!\left(\frac{t}{\tau_0}\right).
\label{eq:bound}
\end{equation}
The accessible barrier grows logarithmically with the simulated time, and aging reduces the gain to a fraction $1-\theta$ of its value without aging. Increasing the simulated time by a factor $S$ yields
\begin{equation}
\Delta\!\left(\frac{U_0}{k_BT}\right)=(1-\theta)\ln S ,
\label{eq:gain}
\end{equation}
which is independent of the microscopic attempt time $\tau_0$ in Eq.~\eqref{eq:bound}. For a quantitative estimate, we take $\theta\simeq0.75$--$0.88$, the range measured at low forces where barriers are large (Sec.~\ref{sec:aging}); the lowest forces yield values up to $0.97$. A $10^{4}$-fold increase in throughput, a thousand-GPU cluster in place of the
single device used here, raises the accessible $U/k_BT$ by only $2.3$ at $\theta=0.75$ and $1.1$ at $\theta=0.88$. Moving from the present $U/k_BT\approx8$ to a larger barrier of $20$ requires $\Delta(U/k_BT)=12$, hence a speedup $S=\exp[12/(1-\theta)]$: $7\times10^{20}$ at $\theta=0.75$ and $3\times10^{43}$ at $\theta=0.88$. For comparison, the estimated speedup of $10^{20}$ from a million GPUs of this class operating for the age of the universe falls short of the required speedup at $\theta=0.75$ and by more than twenty-three orders of magnitude at $\theta=0.88$. If the observed aging persists, these estimates make the required increase in simulation time impractical through hardware improvements alone. The bound does not depend on the implementation:
Eq.~\eqref{eq:gain} contains no simulation-specific quantity.

Alternative algorithms may avoid the need to simulate the waiting time directly. For the harmonic string, the exact transition-pathway algorithm of Kolton, Rosso, Giamarchi and Krauth~\cite{kolton2009} enumerates the metastable states at $T\to0^{+}$ and returns $U(F)$ directly. Applied to the quartic line it would return the $T\to0^{+}$ barrier exponent of a local, convex but non-harmonic elasticity, a problem for which the KPZ argument of Sec.~\ref{sec:tm} does not obviously apply because the elastic energy is degenerate at zero tilt, $E''(0)=0$; whether that limit realizes scenario~A is an open question, and the method is the natural way to settle it. Rare-event methods that factorize the barrier crossing into stages, forward flux sampling and its relatives~\cite{allen2009}, replace the exponential cost of waiting by a polynomial one, and are the natural finite-temperature route to $U/k_BT\sim20$ here. In the next section we use an equilibrium approach: $\mu$ follows from the equilibrium exponents $\zeta$ and $\theta$ of the disordered line through the creep scaling relation~\cite{SM}, and for a line with local elasticity both are accessible at finite temperature by transfer-matrix methods~\cite{HuseHenley1985}, at sizes far beyond the few-bond window that the dynamics can equilibrate. Minimum-energy-path methods such as GNEB~\cite{bessarab2015}, widely used in skyrmion physics, do not directly probe the finite-temperature mechanism: they compute a $T=0$ barrier, whereas the content of scenario~B is that the relevant stiffness is generated thermally, so a saddle-point search on the bare energy landscape would measure scenario~A by construction. A finite-temperature rare-event campaign would moreover return $U(F,t_w)$, an aging quantity, rather than a steady-state exponent unless $\theta$ saturates.

\subsection{The creep exponent from equilibrium: transfer matrix}\label{sec:tm}

For a directed line whose elastic energy is local in the bond increment, the partition function in a given disorder realization is exact by transfer matrix~\cite{HuseHenley1985}: with $E(\Delta y)=\lambda_q\Delta y^{4}/a^{3}$ the bond energy of the scalar model and $V_i(y)$ the pinning potential on site $i$, $Z_{i+1}(y)=e^{-V_{i+1}(y)/k_BT}\int dy'\,e^{-E(y-y')/k_BT}Z_i(y')$, one convolution per site. We evaluate it on the same discrete model, disorder calibration and six temperatures as the simulations, without bending, on a transverse grid of $2$~nm over $16.4$~$\mu$m, for a line pinned at one end ($y_0=0$) and free at the other, recording at every $N=2^k$ the free energy $F_N=-k_BT\ln Z_N$ and the end-point variance $\langle y_N^{2}\rangle$, over $400$ disorder realizations per temperature (details, including a numerical pitfall specific to strong pinning, in the Supplemental Material~\cite{SM}). The sample-to-sample fluctuation of $F_N$ scales as $N^{\theta}$ and the variance as $N^{2\zeta}$; the creep exponent then follows from the scaling relation~\cite{SM}, $\mu=\theta/(1+\zeta-\theta)$, which for the exact harmonic values $(\theta,\zeta)=(1/3,2/3)$ returns $1/4$. Since statistical tilt symmetry (STS), which for a harmonic line gives
$\theta=2\zeta-1$, is broken by the quartic term, $\theta$ is measured and not inferred from $\zeta$. The method is calibrated on the harmonic disordered line under the same protocol, which returns $\theta=0.300$ and $\zeta=0.670$ against the exact $1/3$ and $2/3$ at $\sigma_t=0.05$; the finite-$N$ offset of $\theta$ depends on the tension and on the temperature (the matched control below, at $\sigma_t=0.050$--$0.085$, returns $0.360$ on average and $0.369$ at $k_BT=0.120$ for nearly the same tension as
the calibration). This systematic variation of $0.03$--$0.07$ exceeds the paired differences reported below, motivating comparisons at equal tension and temperature for the same disorder realizations.

\begin{figure*}[t]
\includegraphics[width=\textwidth]{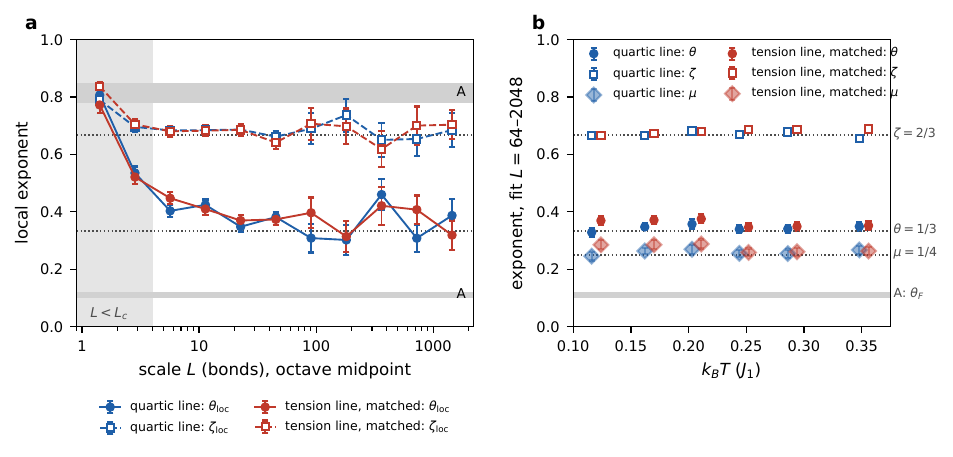}
\caption{Equilibrium exponents of the disordered quartic line by exact transfer matrix, against a tension line with the exactly matched $\sigma_t=\sigma_{\rm eff}(T)$ of Eq.~\eqref{eq:exact}, same disorder, same
protocol. (a)~Local exponents per octave from $L=1$ to $2048$ at $k_BT=0.207$ ($3000$ realizations to $L=64$, $400$ beyond); bands mark the scenario-A predictions, dotted lines the harmonic $1/3$ and $2/3$. The two lines coincide in every octave; the rise below $L_c$ is the single-well regime and is shared.
(b)~$\theta$ (filled), $\zeta$ (open) and $\mu=\theta/(1+\zeta-\theta)$ (large) fitted over $L=64$--$2048$ at the six temperatures, bootstrap error bars.}
\label{fig:tm}
\end{figure*}

Figure~\ref{fig:tm}b gives the result. Fitted over $N=64$--$2048$, the disordered quartic line has $\theta=0.328$--$0.357$ and $\zeta=0.655$--$0.681$ at the six temperatures, with bootstrap uncertainties of $0.015$ and $0.012$; the means are $\theta=0.343\pm0.005$ and $\zeta=0.669\pm0.004$, and $\mu=0.259\pm0.004$, with no trend in temperature. Scenario~A, which requires $\theta\simeq0.11$ and $\zeta\gtrsim0.78$, is excluded by more than ten standard deviations in $\theta$ and by more than eight in $\zeta$ at every temperature; scenario~B is within $1.5\sigma$ at each. A tension line with the exact tension of Eq.~\eqref{eq:exact} at each temperature, run under the identical protocol, gives $\theta=0.360\pm0.005$ and $\zeta=0.680\pm0.004$; the paired differences, quartic minus tension, are $\Delta\theta=-0.017\pm0.006$ and $\Delta\zeta=-0.010\pm0.005$ ,small, of the sign opposite to scenario~A, and leaving both lines within $0.03$ of theharmonic values.

To test whether scenario~A describes an intermediate range below $L^{*}$, we examine the local exponents per octave (Fig.~\ref{fig:tm}a), which the point-to-line construction gives from a single propagation down to $L=1$. From $L=8$ upward every octave has $\theta_{\rm loc}=0.3$--$0.5$ and $\zeta_{\rm loc}=0.6$--$0.7$. Below $L_c\simeq4$ bonds both exponents rise ($\theta_{\rm loc}\to0.8$, $\zeta_{\rm loc}\to0.8$ for $L=1\to2$), and a similar increase occurs for the matched tension line: the paired differences over $3000$ realizations are $|\Delta\theta_{\rm loc}|\le0.04$ and
$|\Delta\zeta_{\rm loc}|\le0.05$ in every octave from $1\to2$ to $32\to64$, and $\theta_{\rm loc}$ never approaches $1/9$. The behavior below $L_c$ is thus consistent with the single-well regime rather than a distinct quartic regime. This interpretation agrees with the clean-line result of Sec.~\ref{sec:roughness}: without bending the second moment of the quartic line is that of a tension line already at one bond, so the disorder-induced roughness inherits the tension from the start.
This behavior is consistent with directed-polymer universality~\cite{HuseHenley1985,KPZ1986}: a local convex bond energy with finite increment variance is, under coarse graining, the diffusion term of the KPZ equation with a renormalized coefficient, and the exponents $(1/3,2/3)$ do not depend on that coefficient. The transfer-matrix results establish the length scales over which this behavior is observed and quantify the finite-size corrections. The quartic term affects the amplitude: $\langle y_N^{2}\rangle$ of the quartic line is $0.70$ times that of the matched tension line at every $N$, because the $\Delta y^{4}$ tail resists the large excursions that the wells demand. The change in amplitude is not accompanied by a change in the scaling exponents.

We extend the transfer-matrix calculation to the scalar chain by including bending. The state is now the pair $(y_i,\Delta y_i)$, which increases the computational cost. We consider the chain with $\kappa=1.19$ (the clean version reproduces the $\sigma_{\rm eff}(T)$ of Sec.~\ref{sec:sigma},
$0.040$--$0.063$ with exponent $0.61$~\cite{SM}). Over $200$ realizations to $N=1024$ at the six temperatures the disordered chain gives $\theta=0.339\pm0.015$, $\zeta=0.664\pm0.007$ and $\mu=0.257\pm0.014$; its matched control, a tension-plus-bending line with the chain's own clean $\sigma_{\rm eff}(T)$ and $\kappa$, gives $\theta=0.363\pm0.014$ and $\zeta=0.639\pm0.018$, paired differences $\Delta\theta=-0.023\pm0.017$ and $\Delta\zeta=+0.028\pm0.015$ (inverse-variance-weighted means of the six per-temperature differences; the unweighted mean of $\Delta\zeta$ is $+0.025$). For the chain the calibrated scenario~A predicts $\zeta\simeq0.74$ and $\mu\simeq0.15$ (Table~SI of the Supplemental Material~\cite{SM}); it is excluded by $11$ and $7$ standard deviations, while its $\theta\simeq0.30$ at $n_{\rm eff}=2.6$ would not by itself discriminate. Despite bending accounting for about $70\%$ of its elastic energy, the scalar chain exhibits equilibrium scaling consistent with that of the bare quartic line over $L\le1024$.

The temperature dependence of the barrier scale, the last row of Table~\ref{tab:scenarios}, is accessible here as well. Scenario~B predicts $U_c\propto\sigma_{\rm eff}^{1/3}\propto T^{1/6}$, but at fixed $N$ the
free-energy fluctuation $\Delta F(N)\sim U_c(N/L_c)^{\theta}$ with $L_c\propto\sigma^{2/3}$ carries only $\sigma^{1/3-2\theta/3}=\sigma^{1/9}\propto T^{1/18}$: a weak signal, which is why the Arrhenius route of
Sec.~\ref{sec:creep} could not resolve it. It can be isolated by comparing two tension lines that differ in nothing but the temperature dependence of the tension, one with $\sigma_t$ fixed at $0.0651$, one with $\sigma_t=\sigma_{\rm eff}(T)$ of Eq.~\eqref{eq:exact}, on the same disorder. The ratio of their ${\rm std}(F_N)$ rises monotonically from $0.973$ to $1.058$ across the six temperatures, with a differential exponent $d\ln({\rm ratio})/d\ln T=+0.07\pm0.04$ against the predicted $+0.056$, and the quartic line follows the matched one. The measured temperature dependence of the amplitude is consistent with scenario~B.

The crossover $L^{*}$ located in Sec.~\ref{sec:crossover} is therefore a crossover of the thermal statistics, the non-Gaussianity that $\gamma(L)$ and the Binder cumulant measure, and no corresponding crossover in disorder-induced roughness is resolved over the investigated scales.

\section{Discussion}
For the bare quartic line, the simulations reproduce the exact tension $[\Gamma(1/4)/\Gamma(3/4)]\sqrt{\lambda_qk_BT/a}$ of Eq.~\eqref{eq:exact} to within the reported numerical precision, with a thermal exponent of $0.495$ compared with the theoretical value of $1/2$. The transfer-matrix calculations yield equilibrium exponents of $\theta=0.34$ and $\zeta=0.67$, close to those of a line with harmonic tension. Comparison with the matched tension line over $L=1$-$2048$ reveals no distinct regime of quartic scaling, as proposed in scenario~A. The crossover at $L^{*}\simeq10$--$30$ bonds concerns the thermal statistics of the scalar chain and is not accompanied by a corresponding crossover in the disorder-induced roughness. These results are consistent with directed-polymer universality for local convex elasticity and identify the magnitude and temperature dependence of the effective tension associated with the quartic interaction.

The virial analysis shows that the scalar chain cannot be regarded as a purely quartic line, since its effective degree of homogeneity is $n_{\rm eff}\simeq2.6$. A direct comparison of the Flory estimate at this value of $n_{\rm eff}$ with the exact harmonic roughness exponent of $2/3$ would obscure the difference between the scenarios because of the systematic error of the Flory approximation. In the transfer-matrix calculations, each model is compared with a line that has the corresponding effective tension and is subject to the same disorder. The paired differences between the exponents reduce the influence of finite-size effects on the comparison.

In the strong-pinning regime studied here, aging at low driving forces prevents a direct determination of the asymptotic creep exponent within the accessible simulation time. The bound derived in
Sec.~\ref{sec:viability} quantifies this limitation. The equilibrium exponents of the disordered quartic line, $\theta=0.34\pm0.01$ and $\zeta=0.67\pm0.01$, give $\mu=0.26\pm0.01$ through the creep scaling relation (Sec.~\ref{sec:tm}), which applies in the weak-collective-pinning regime. The small deviation from $1/4$ is consistent with the finite-size corrections observed in the matched tension line. Direct dynamical confirmation of the inferred exponent remains necessary and could be pursued using rare-event sampling. More generally, when creep exponents are inferred from velocity-force data over one or two decades in force and at barriers of a few $k_BT$, the stationarity of the velocity should be checked.
Equation~\eqref{eq:bound} quantifies the accessible barrier range if aging persists.

Reference~\cite{silva2026paper1} established the harmonic$\to$quartic crossover in the static thermal statistics; the present work identifies a further crossover associated with the emergent tension and examines its consequences in the presence of quenched disorder and an external drive. The reduced depinning threshold reported in Ref.~\cite{silva2026paper2} characterizes the collective response of the same chain at zero temperature. The decrease in the thermal exponent at $L=4$--$5$ reported in Ref.~\cite{silva2026paper1} can now be attributed, at least in part, to the onset of the tension-dominated regime.

Anharmonic elasticity also affects depinning at $T=0$: quartic corrections drive the depinning transition into the quenched-KPZ universality class, $\zeta_{\rm qKPZ}\simeq0.63$~\cite{rosso2001,tang1992,leschhorn1993}, consistent with the free-flow roughness measured in Ref.~\cite{silva2026paper2}. At $T>0$, we find a different consequence of the quartic
elasticity: thermal fluctuations generate an effective tension. Statistical tilt symmetry, which protects the harmonic exponents, is broken here, so the usual symmetry-based relation between the
equilibrium exponents cannot be assumed~\cite{SM}. The skyrmion chain thus provides a model in which the effects of elastic nonlinearity can be studied without a bare harmonic tension. The aging observed under strong pinning may also be relevant to skyrmion racetrack devices operating below the depinning threshold, where the motion of interacting skyrmions through disorder is required. In the regime
investigated here, no steady velocity is reached at low driving forces within the accessible simulation time.

\section{Conclusion}
A magnetic skyrmion chain realizes an elastic line whose transverse confinement is geometrically quartic, and thermal fluctuations generate an effective tension from the quartic elasticity. On the bare quartic line the tension is exactly $\sigma_{\rm eff}=[\Gamma(1/4)/\Gamma(3/4)]\sqrt{\lambda_qk_BT/a}$, in close agreement with the simulations, which reproduce the
$T^{1/2}$ dependence. In the strong-pinning regime studied here, stationary velocities are found only for activation barriers of $1.6$--$8.3\,k_BT$. At lower driving forces, the velocity decays with time, consistent with a logarithmic increase in the effective barrier. The accessible barrier is limited by $U_0/k_BT\leq(1-\theta_{\rm age})\ln(t/\tau_0)$, where $\theta_{\rm age}$ approaches unity at the lowest forces. If the observed aging persists, reaching barriers of $20\,k_BT$ would require increasing the simulation time by factors of $10^{21}$--$10^{43}$.

The transfer-matrix calculations for the disordered quartic line yield equilibrium exponents $\theta=0.34\pm0.01$ and $\zeta=0.67\pm0.01$ over the six temperatures studied, with no distinct quartic scaling regime between $L=1$ and $2048$ bonds. The scalar chain with bending included gives $\theta=0.34\pm0.02$ and $\zeta=0.66\pm0.01$ by the same method.
For both models, the equilibrium scaling relation predicts $\mu=0.26\pm0.01$ in the weak-collective-pinning regime, consistent with the harmonic value of $1/4$. Thus, quartic elasticity modifies the effective tension without changing the equilibrium universality class. A direct dynamical test of the predicted creep exponent remains open and could be pursued using rare-event sampling.
\begin{acknowledgments}
The authors acknowledge financial support from CNPq and FAPES (Grant No. TO1034/2025), support from INCT/CNPq - Spintr\^{o}nica e Nanoestruturas Magn\'{e}ticas Avan\c{c}adas (INCT-SpinNanoMag), and the computational resources provided by the Sci-Com Lab.
\end{acknowledgments}

\bibliographystyle{apsrev4-2}
\bibliography{references}

\end{document}